\documentclass[twocolumn]{autart}

\usepackage{graphicx}
\usepackage{wrapfig}
\usepackage{xcolor}
\usepackage{amsmath}
\usepackage{amssymb}
\usepackage{mathtools}
\usepackage{booktabs}
\usepackage{array}
\usepackage{enumitem}
\usepackage{algorithm}
\usepackage{algpseudocode}
\usepackage[numbers,sort&compress]{natbib}

\setlist[enumerate]{leftmargin=*,itemsep=1pt,topsep=2pt}

\newcommand{\m}{\mathbb}
\newcommand{\R}{\mathbb R}
\newcommand{\I}{\mathbb I}
\newcommand{\mb}{\mathbf}
\newcommand{\diag}{\text{diag}}

\newtheorem{Assumption}{Assumption}
\newtheorem{Theorem}{Theorem}
\newtheorem{Proposition}{Proposition}
\newtheorem{Corollary}{Corollary}

\newtheorem{Remark}{Remark}

\begin{document}
\begin{frontmatter}

\title{Kernel-based data-driven moving horizon estimation with batch state predictors\thanksref{footnoteinfo}}

\thanks[footnoteinfo]{This research is supported by the National Research Foundation, Singapore, and PUB, Singapore's National Water Agency under its RIE2025 Urban Solutions and Sustainability (USS) (Water) Centre of Excellence (CoE) Programme, awarded to Nanyang Environment \& Water Research Institute (NEWRI), Nanyang Technological University, Singapore (NTU). This research is also supported by the Ministry of Education, Singapore, under its Academic Research Fund Tier 1 (RG95/24). Any opinions, findings and conclusions or recommendations expressed in this material are those of the author(s) and do not reflect the views of the National Research Foundation, Singapore, and PUB, Singapore's National Water Agency.}

\author[Singapore1]{Zenghong Huang}\ead{zenghong.huang@ntu.edu.sg},~
\author[Singapore2]{Xuewen Zhang}\ead{xuewen001@e.ntu.edu.sg},~
\author[USA1]{Zhaojian Li}\ead{lizhaoj1@egr.msu.edu},~
\author[Singapore1,Singapore2]{Xunyuan Yin\corauthref{cor}}\ead{xunyuan.yin@ntu.edu.sg}
\corauth[cor]{Corresponding author}

\address[Singapore1]{Nanyang Environment and Water Research Institute, Nanyang Technological University, 1 CleanTech Loop, 637141, Singapore}
\address[Singapore2]{School of Chemistry, Chemical Engineering and Biotechnology, Nanyang Technological University, 62 Nanyang Drive, 637459, Singapore}
\address[USA1]{Department of Mechanical Engineering, Michigan State University, East Lansing, MI 48824, USA}

\begin{abstract}
This paper proposes a kernel-based moving horizon estimation (MHE)
method for discrete-time nonlinear systems with unknown dynamics.
\textcolor{black}{A kernel ridge regression (KRR) batch state predictor, mapping a finite input-output window to the corresponding state sequence, is fitted to offline input-output trajectories with synchronized state data, avoiding online evaluation of an explicit dynamics model.} \textcolor{black}{A first-order Taylor linearization using the analytical predictor Jacobian retains the local effect of an output-window correction. Eliminating this correction analytically yields a strictly convex state-only quadratic program (QP) with a regressor-dependent positive-definite weighting matrix. Feasibility and optimality of this QP, combined with a KRR prediction-error bound, yield a deterministic estimation-error bound. Under the stated finite-window reconstruction and KRR approximation assumptions, the estimation error satisfies an $L$-step error recursion. If the regressor-dependent contraction coefficient remains uniformly below one and the prediction residuals are bounded, the recursion yields an asymptotic bound on the estimation error. In the simulated reactor-separator case study, the proposed estimator achieves estimation accuracy close to the locally solved nonconvex reference with substantially less online computation.}
\end{abstract}


\end{frontmatter}

\section{Introduction}\label{sec:introduction}
\textcolor{black}{Moving horizon estimation (MHE) is widely used for constrained nonlinear state estimation because it can explicitly account for nonlinear dynamics and constraints on states, process disturbances, and measurement noise within a finite-horizon optimization problem \cite{rao2003constrained}. Robust stability and real-time implementation of model-based MHE, including nonlinear MHE (NMHE), have been studied extensively \cite{schiller2023lyapunov,alessandri2025robust}.}

A fundamental limitation of these MHE schemes is their reliance on an accurate  dynamics model. For many complex systems, deriving and calibrating such models can be challenging and time-consuming. \textcolor{black}{This has motivated data-driven estimation methods that reduce reliance on first-principles models.} In particular, Willems' fundamental lemma has enabled data-driven MHE for linear systems with robustness guarantees \cite{wolff2024robust,van2020willems}. These methods primarily address linear systems, which motivates extensions to nonlinear state estimation.

\textcolor{black}{Data-driven MHE can use learned dynamical representations, including \textcolor{black}{models fitted by dynamic mode decomposition with control (DMDc) \cite{proctor2016dynamic}, }Gaussian-process (GP) models, neural dynamical models \cite{flaus1997moving}, \textcolor{black}{and Koopman-based models \cite{yin2023data,li2024data}. }\textcolor{black}{These approaches retain a model of state evolution in the estimation problem. }For example, GP-based MHE uses posterior means to approximate the system dynamics and posterior variances to account for model uncertainty in the cost weights \cite{wolff2025gp}.}

\textcolor{black}{A complementary viewpoint is finite-window state reconstruction, which infers state information from input-output histories and is related to finite-memory observers and state encoders \cite{moraal2002observer,beintema2021encoder}. In the encoder-based identification method of \cite{beintema2021encoder}, an encoder estimates the initial state of each data segment for simulation with a learned state-space model. \textcolor{black}{The proposed predictor instead maps finite input-output windows directly to state trajectories, using synchronized offline state measurements for training, without learning a separate state-transition model.}}

\textcolor{black}{Kernel methods have been used for nonlinear-system approximation and the estimation of controllability and observability quantities \cite{bouvrie2017kernel,bouvrie2017quantities}, kernel-based input-output system analysis \cite{van2022kernel}, and Koopman spectral analysis \cite{kevrekidis2016kernel}. Random-feature methods \cite{rahimi2007random}, neural networks, regression trees, and boosting methods \cite{hastie2009elements} can also be used to approximate this finite-window mapping. \textcolor{black}{Kernel ridge regression (KRR)} is adopted here because it \textcolor{black}{admits a closed-form regularized fit \cite{scholkopf2001generalized}.} For smooth kernels, the fitted predictor can be differentiated analytically with respect to the window data, giving the Jacobian used in the online linearization. Deterministic kernel approximation results further provide tools for bounding prediction errors in terms of function regularity, data coverage, and bounded offline residuals \cite{maddalena2021deterministic,fasshauer2011positive}.}

\textcolor{black}{Embedding the KRR predictor in MHE allows prior state information and state constraints to be incorporated. To account for measurement noise, a correction to the measured output window is included as a penalized decision variable. \textcolor{black}{Because this correction enters the nonlinear KRR predictor, the resulting online estimation problem is generally nonconvex.} Moreover, the effects of finite-window reconstruction and KRR approximation errors on the resulting state estimates must be quantified. \textcolor{black}{These issues motivate the proposed kernel-based nonlinear moving horizon estimation (KNMHE) scheme.} The main contributions are as follows.}
\begin{enumerate}
\color{black}
\item {State-only KNMHE formulation:}
\textcolor{black}{A first-order Taylor linearization retains the local effect of a penalized output-window correction. Exact elimination of the auxiliary variables from the affine formulation yields a strictly convex state-only QP under convex polyhedral state constraints. The correction is absorbed into a regressor-dependent weighting matrix determined by the predictor Jacobian. \textcolor{black}{Unlike learned-dynamics MHE, the online formulation uses the finite-window state predictor directly and does not propagate a learned state-transition model.}}
\item {Batch-state prediction-error analysis:}
Under finite-window reconstruction and KRR approximation assumptions, we derive a deterministic batch-state prediction-error bound accounting for reconstruction error, disturbances, offline mismatch, data coverage, and regularization.
\item {Estimator error and contraction analysis:}
\textcolor{black}{We derive an estimation-error recursion directly from feasibility and optimality of the implemented QP, propagating the prior estimation error and batch-state prediction error. Under the stated assumptions, an $L$-step estimation-error contraction bound follows when the regressor-dependent contraction coefficient remains uniformly below one and the prediction residuals are bounded.}
\end{enumerate}

\color{black}
\textit{\textcolor{black}{Notation:}} $\R$ and $\I$ denote the sets of real numbers and integers, respectively, and $\I_{[i,j]}:=\{i,i+1,\ldots,j\}$. Given a sequence $\{a_k\}$, define $a_{[i,j]}:=[a_i^\top\ \cdots\ a_j^\top]^\top$. \textcolor{black}{For $p,q\in\R^d$, $\langle p,q\rangle:=p^\top q$. \textcolor{black}{For $S\succeq0$, $\|a\|_S^2:=a^\top Sa$.} An unweighted norm without a subscript is the Euclidean or \textcolor{black}{induced spectral norm}. We use $\lambda_{\min}(S)$ and $\lambda_{\max}(S)$ for the extreme eigenvalues of a symmetric matrix and \textcolor{black}{$I$ for an identity matrix of appropriate dimension.} The symbol $\diag(\cdot)$ denotes block-diagonal assembly.
Tildes denote offline data, hats denote learned or
	estimated quantities, and bars denote bounds.}

\section{\textcolor{black}{Problem Formulation and Finite-Window Reconstruction}}\label{sec:prelim}
\subsection{System Description and Estimation Problem}
Consider the unknown discrete-time system
\begin{subequations}\label{eq:system}
\begin{align}
x_{k+1}&=f(x_k,u_k)+\textcolor{black}{w_{k+1}},\\
y_k&=h(x_k,u_k)+v_k,
\end{align}
\end{subequations}
where $x_k\in\m X\subset\R^n$, $u_k\in\R^m$, and $y_k\in\R^p$ \textcolor{black}{denote the state, known input, and measured output at time $k$, respectively}, \textcolor{black}{with $\m X$ a nonempty convex polyhedron containing the considered state trajectories. The process noise $w_{k+1}\in\R^n$ represents the aggregate uncertainty accumulated over the transition from $k$ to $k+1$, with its subscript indicating the end of this transition}, and $v_k\in\R^p$ is the measurement noise at time $k$. Both are unknown. The set $\m X$ defines the state constraints used by the estimator. \textcolor{black}{The functions $f$ and $h$ denote the state-transition and output functions, respectively.}

The offline data $\{(\tilde x_k,\tilde u_k,\tilde y_k)\}_{k=0}^{N-1}$ are collected from trajectories of system~\eqref{eq:system} and contain input, output, and state measurements.
\textcolor{black}{Although such state measurements may be unavailable during  online operation, they can be collected offline using laboratory analyzers or specialized high-precision sensors that are impractical for continuous deployment \cite{wolff2024robust}.} In the online stage, only $u_k$ and $y_k$ are used. For a selected window $L$, define
\begin{equation*}
\begin{aligned}
\mb x_k:=x_{[k-L,k]}\in\R^{n(L+1)},\,
z_k:=\begin{bmatrix}u_{[k-L,k-1]}\\y_{[k-L,k-1]}\end{bmatrix}
\in\R^{(m+p)L},
\end{aligned}
\end{equation*}
\textcolor{black}{where $\mb x_k$ is the true state stack, and $z_k$ is the available online input-output regressor.}
\color{black}

For each $\ell\in\I_{[L,N-1]}$, the corresponding offline measured state stack and regressor are $\tilde{\mb x}_\ell:=\tilde x_{[\ell-L,\ell]}$ and $\tilde z_\ell:=[\tilde u_{[\ell-L,\ell-1]}^\top\ \tilde y_{[\ell-L,\ell-1]}^\top]^\top$, respectively.
\color{black}
\textcolor{black}{To separate measurement noise from the finite-window reconstruction error, define the measurement-noise-free regressor}
\color{black}
\begin{equation}\label{eq:clean-query}
z_k^0:=z_k-E_Lv_{[k-L,k-1]},\,\, E_L:=\begin{bmatrix}0_{mL\times pL}\\I_{pL}\end{bmatrix}.
\end{equation}\color{black}
The objective is to develop a data-driven moving horizon estimator for $x_k$ using the offline data and the measured input-output window $z_k$, without evaluating $f$ or $h$ online. The analysis aims to establish an estimation-error bound and sufficient conditions for $L$-step contraction.

\subsection{\textcolor{black}{Finite-Window Reconstruction}}
\color{black}
Recursive application of \eqref{eq:system} defines a batch map $\Psi_L$ such that
$\mb x_k=\Psi_L(x_{k-L},u_{[k-L,k-1]},\textcolor{black}{w_{[k-L+1,k]}})$. \textcolor{black}{To formulate approximate finite-window reconstruction, let the compact region $\m Z_L^+$ contain all offline regressors $\{\tilde z_\ell\}_{\ell=L}^{N-1}$ and the considered online regressors $z_k$ and $z_k^0$. \textcolor{black}{In practice, $\m Z_L^+$ can be specified as a compact set of length-$L$ input-output windows consistent with the admissible or expected operating ranges of the inputs and measured outputs.} On this common region, consider a map $\Theta_L:\m Z_L^+\to\m X$ and define its reconstruction residual by}
\color{black}
\begin{equation}\label{eq:reconstruction}
\color{black}x_{k-L}=\Theta_L(z_k^0)\color{black}+e_k^{\rm rec},
\end{equation}
\textcolor{black}{where $e_k^{\rm rec}$ is the finite-window initial-state reconstruction residual. Although $z_k^0$ excludes measurement noise, it retains the effect of process disturbances on the output window.}
\color{black}
Using the reconstructed initial state, define the nominal finite-window \textcolor{black}{input-output-to-state} map by
\begin{equation*}
\Phi_L(z):=\Psi_L(\Theta_L(z),[I_{mL}\ 0]z,0).
\end{equation*}
\color{black}
The effects of the reconstruction residual, process noise, and measurement noise on the batch state trajectory can be decomposed as
\begin{flalign}\label{eq:residual-decomposition}
\color{black}\delta_k&\color{black}:=\mb x_k-\Phi_L(z_k)\nonumber\\
&=\begin{aligned}[t]
&\mb x_k-\Psi_L(x_{k-L},u_{[k-L,k-1]},0)\\
&+\Psi_L(x_{k-L},u_{[k-L,k-1]},0)-\Phi_L(z_k^0)\\
&+\Phi_L(z_k^0)-\Phi_L(z_k).
\end{aligned}
\end{flalign}
Hence, the actual batch state trajectory can be written as
\begin{equation}\label{eq:batch-map}
\textcolor{black}{\mb x_k=\Phi_L(z_k)+\delta_k.}
\end{equation}

\begin{Assumption}[\textcolor{black}{Finite-window reconstruction}]\label{ass:residual}
There exist constants $\bar e_{\rm rec}^{0},L_{{\rm rec},w}\geq0$ such that $\|e_k^{\rm rec}\|\leq\bar e_{\rm rec}^{0}+L_{{\rm rec},w}\|\textcolor{black}{w_{[k-L+1,k]}}\|$.
Moreover, for the considered trajectories, $\Psi_L$ is Lipschitz continuous in its initial-state and disturbance arguments with constants $L_{\Psi,x}$ and $L_{\Psi,w}$, respectively, and $\Phi_L$ is Lipschitz continuous on $\m Z_L^+$ with constant $L_{\Phi,z}$.
\end{Assumption}
Since $\|E_L\|=1$, \textcolor{black}{define} $\bar\delta_{\rm rec}:=L_{\Psi,x}\bar e_{\rm rec}^{0}$, $L_w:=L_{\Psi,w}+L_{\Psi,x}L_{{\rm rec},w}$, and $L_v:=L_{\Phi,z}$. Under Assumption~\ref{ass:residual}, the decomposition in \eqref{eq:residual-decomposition} gives
\begin{flalign}\label{eq:online-residual}
\color{black}\|\delta_k\|
&\leq L_{\Psi,w}\|\textcolor{black}{w_{[k-L+1,k]}}\|
+L_{\Psi,x}\|e_k^{\rm rec}\|\nonumber\\
&\quad+L_{\Phi,z}\|E_Lv_{[k-L,k-1]}\|\nonumber\\
&\leq\bar\delta_{\rm rec}
\color{black}+L_w\|\textcolor{black}{w_{[k-L+1,k]}}\|
+L_v\|v_{[k-L,k-1]}\|.
\end{flalign}
\textcolor{black}{The constant $\bar e_{\rm rec}^{0}$ bounds the nominal finite-window reconstruction error, whereas $L_{{\rm rec},w}$ scales the disturbance term in this bound. Conceptually, the reconstruction requirement is closely related to finite-horizon observability. For a fixed input window, an injective state-to-measurement map with a locally Lipschitz inverse allows exact reconstruction of the initial state from the noise-free output window. In the nominal case, these properties allow $\bar e_{\rm rec}^{0}=0$ \cite{moraal2002observer}. In the linear time-invariant case, this reduces to the standard finite-horizon observability condition: full column rank of the $L$-step observability matrix guarantees unique and locally Lipschitz reconstruction of the initial state. Exact finite-window reconstruction requires uniqueness of the initial state, whereas detectability allows unobservable state differences that decay over time \cite{schiller2023lyapunov,knufer2023nonlinear}. A larger $L$ may improve finite-window reconstruction, but increases the dimensions of $\mb x_k$ and $z_k$ and makes offline coverage of $\m Z_L^+$ more demanding.}

\color{black}
\section{Kernel-Based Nonlinear MHE}\label{sec:KNMHE}

\color{black}
\subsection{KRR-Based Batch State Predictor}
Let $\kappa$ be a positive-definite kernel with reproducing kernel
Hilbert space (RKHS) $\m H$. \textcolor{black}{For each $i\in\I_{[1,n(L+1)]}$, KRR approximates the $i$th component $\Phi_L^i$ of $\Phi_L$ using the scalar training targets $\tilde{\mb x}_\ell^i$.} The corresponding estimate $\hat\phi_L^i$
is obtained by solving the following KRR problem \cite{scholkopf2001generalized}:
\begin{equation}\label{eq:krr-training}
\hat\phi_L^i
=\arg\min_{\phi_L^i\in\m H}
\sum_{\ell=L}^{N-1}
\left(\tilde{\mb x}_\ell^i-\phi_L^i(\tilde z_\ell)\right)^2
+\lambda\|\phi_L^i\|_{\m H}^2.
\end{equation}
The regularization parameter $\lambda>0$ balances the fit to the offline state measurements and the RKHS norm. 
Let $\tilde N=N-L$ and form
$
\tilde X=[\tilde{\mb x}_L\ \cdots\ \tilde{\mb x}_{N-1}],
$
\textcolor{black}{where $\tilde x^i:=[\tilde{\mb x}_L^i\ \cdots\ \tilde{\mb x}_{N-1}^i]$ denotes its $i$th row.}
Define $K\in\R^{\tilde N\times\tilde N}$ and
\begin{equation*}
\begin{aligned}
K_{ij}&:=\kappa(\tilde z_{L+i-1},\tilde z_{L+j-1}),\\
\mb k(z)&:=[\kappa(\tilde z_L,z)\ \cdots\ \kappa(\tilde z_{N-1},z)]^\top.
\end{aligned}
\end{equation*}
By the representer theorem, each solution of \eqref{eq:krr-training} is a finite expansion over the training regressors \cite{scholkopf2001generalized}. \textcolor{black}{The closed-form solution is $\hat\phi_L^i(z)=\tilde x^i(K+\lambda I)^{-1}\mb k(z)$.} Stacking these componentwise solutions gives the full multi-output KRR predictor 
\begin{equation}\label{eq:krr-predictor}
\hat\Phi_L(z)=\tilde X(K+\lambda I)^{-1}\mb k(z),\qquad \lambda>0.
\end{equation}

\color{black}
Let $K_\lambda:=K+\lambda I$. Differentiating \eqref{eq:krr-predictor} gives
\begin{equation}\label{eq:krr-jacobian}
\nabla\hat\Phi_L(z)=\tilde X K_\lambda^{-1}\nabla_z\mb k(z),
\end{equation}
where $\nabla_z\mb k(z)\in\R^{\tilde N\times(m+p)L}$ stacks the row gradients $\nabla_z\kappa(\tilde z_i,z)$ for $i\in\I_{[L,N-1]}$.
For the Gaussian kernel
$\kappa(\tilde z_i,z)=\exp(-\gamma\|\tilde z_i-z\|^2)$,
where $\gamma>0$ is the kernel parameter,
the row associated with $\tilde z_i$ is
$2\gamma\kappa(\tilde z_i,z)(\tilde z_i-z)^\top$.
Both $\hat\Phi_L(z)$ and its analytical Jacobian use
the offline coefficient matrix $\tilde X K_\lambda^{-1}$.
For each offline window, define
$\tilde\delta_\ell:=\tilde{\mb x}_\ell-\Phi_L(\tilde z_\ell)$.
\begin{Assumption}[KRR approximation]\label{ass:krr}
The offline residuals satisfy
$\max_{\ell\in\I_{[L,N-1]}}\|\tilde\delta_\ell\|_\infty
\leq\bar\delta_{\rm off}$.
\textcolor{black}{Each $\Phi_L^i$ belongs to the RKHS $\m H$ of $\kappa$, with
$\|\Phi_L^i\|_{\m H}\leq\tau$, $\tau>0$.}
The kernel is continuously differentiable near
$\m Z_L^+\times\m Z_L^+$, and the Jacobian in
\eqref{eq:krr-jacobian} is Lipschitz continuous on $\m Z_L^+$.
\end{Assumption}
\textcolor{black}{As the offline counterpart of $\delta_k$ in \eqref{eq:residual-decomposition}, $\tilde\delta_\ell$ includes finite-window reconstruction error and offline process- and measurement-noise effects. If the offline state measurements are additionally affected by bounded measurement errors, these errors are also included in $\tilde\delta_\ell$ and hence covered by $\bar\delta_{\rm off}$.} \textcolor{black}{The RKHS condition supports the deterministic error bound \cite{maddalena2021deterministic}.} The stated smoothness condition holds for Gaussian kernels on compact regions. More generally, it follows from bounded second derivatives on $\m Z_L^+$.

Since $K\succeq0$, the regularized matrix $K+\lambda I$ is positive definite for every $\lambda>0$. The error bound below additionally requires $K\succ0$ so that the interpolation inverse $K^{-1}$ used in the power function is well defined. For the Gaussian kernel, this condition holds when the retained regressors are pairwise distinct \cite{fasshauer2011positive}. Define the power function and the componentwise KRR error bound
\begin{flalign}
\color{black}\mathcal P(z)&\color{black}:=\sqrt{\kappa(z,z)-\mb k(z)^\top K^{-1}\mb k(z)},\label{eq:power-function}\\
\mathcal E_i(z)&:=\tau\mathcal P(z)
+\bar\delta_{\rm off}\|K^{-1}\mb k(z)\|_1\nonumber\\
&\quad+\lambda\left|\tilde x^i K^{-1}K_\lambda^{-1}\mb k(z)\right|,\label{eq:krr-bound}\\
\mathcal E(z)&:=\sqrt{\sum_{i=1}^{n(L+1)}\mathcal E_i^2(z)}.\nonumber
\end{flalign}
The three terms account for kernel-space coverage, the bounded offline data residual, and regularization, respectively \cite{maddalena2021deterministic,fasshauer2011positive}.

\begin{Proposition}[\textcolor{black}{Prediction-error bound}]\label{prop:batch-residual}
Under Assumptions~\ref{ass:residual}--\ref{ass:krr}, if $K\succ0$, then every $z_k\in\m Z_L^+$ satisfies
\begin{equation}\label{eq:batch-residual-bound}
\begin{aligned}
\|\mb x_k-\hat\Phi_L(z_k)\|&\leq\mathcal R_k,\\
\mathcal R_k&:=\bar\delta_{\rm rec}+L_w\|\textcolor{black}{w_{[k-L+1,k]}}\|\\
&\quad+L_v\|v_{[k-L,k-1]}\|+\mathcal E(z_k).
\end{aligned}
\end{equation}
\end{Proposition}
\begin{pf}
Let $\tilde\Delta:=[\tilde\delta_L\ \cdots\ \tilde\delta_{N-1}]$ and define $\tilde X_\Phi:=\allowbreak[\Phi_L(\tilde z_L)\ \cdots\ \Phi_L(\tilde z_{N-1})]$. Then $\tilde X=\tilde X_\Phi+\tilde\Delta$. Let $\tilde x_\Phi^i$, $\tilde x^i$, and $\tilde\delta^i$ denote the $i$th rows of $\tilde X_\Phi$, $\tilde X$, and $\tilde\Delta$, respectively. Adding and subtracting the kernel interpolant and using
$K^{-1}-K_\lambda^{-1}=\lambda K^{-1}K_\lambda^{-1}$ give
\begin{flalign*}
\Phi_L^i(z)-\hat\phi_L^i(z)
={}&\Phi_L^i(z)-\tilde x_\Phi^iK^{-1}\mb k(z)
-\tilde\delta^iK^{-1}\mb k(z)\\
&+\lambda\tilde x^iK^{-1}K_\lambda^{-1}\mb k(z)\\
={}&\Phi_L^i(z)-\tilde x_\Phi^iK^{-1}\mb k(z)\\
&+\lambda\tilde x_\Phi^iK^{-1}K_\lambda^{-1}\mb k(z)
-\tilde\delta^iK_\lambda^{-1}\mb k(z).
\end{flalign*}

The first identity yields the explicit componentwise bound below,
whereas the equivalent second identity makes explicit that the
offline residual enters through $K_\lambda^{-1}$.
Since $\|K_\lambda^{-1}\|_2=(\lambda_{\min}(K)+\lambda)^{-1}$, the propagation of the offline residual depends on $\lambda$, the spectrum of $K$, and the kernel vector $\mb k(z)$.
For the first expression, the standard RKHS power-function
interpolation bound \cite{fasshauer2011positive} and the
componentwise offline bound give
\begin{flalign*}
\left|\Phi_L^i(z)-\tilde x_\Phi^iK^{-1}\mb k(z)\right|
&\leq\|\Phi_L^i\|_{\m H}\mathcal P(z)
\leq\tau\mathcal P(z),\\
\left|\tilde\delta^iK^{-1}\mb k(z)\right|
&\leq\sum_{\ell=L}^{N-1}|\tilde\delta_\ell^i|
\left|[K^{-1}\mb k(z)]_{\ell-L+1}\right|\nonumber\\
&\leq\bar\delta_{\rm off}\|K^{-1}\mb k(z)\|_1.
\end{flalign*}

Applying the triangle inequality to the first equality above therefore yields
$
|\Phi_L^i(z)-\hat\phi_L^i(z)|\leq\mathcal E_i(z).
$
Stacking the componentwise inequalities and then using \eqref{eq:batch-map} and \eqref{eq:online-residual} gives
\begin{flalign*}
\|\hat\Phi_L(z)-\Phi_L(z)\|^2
&\leq\sum_{i=1}^{n(L+1)}\mathcal E_i^2(z)
=\mathcal E^2(z),\\
\|\mb x_k-\hat\Phi_L(z_k)\|
&\leq\|\mb x_k-\Phi_L(z_k)\|
+\mathcal E(z_k)\\
&\leq\bar\delta_{\rm rec}+L_w\|w_{[k-L+1,k]}\|\\
&\quad+L_v\|v_{[k-L,k-1]}\|+\mathcal E(z_k).\qquad\qed
\end{flalign*}
\end{pf}
Proposition~\ref{prop:batch-residual} is evaluated at the measured regressor $z_k$, while the unavailable $z_k^0$ appears only in the noise decomposition. \textcolor{black}{The power function $\mathcal P(z)$ measures local data coverage in the geometry induced by the kernel choice and bandwidth.} For a fixed strictly positive-definite kernel, it vanishes at the training sites and is nonincreasing as distinct training windows are added \cite{fasshauer2011positive}. Increasing the regressor dimension $(m+p)L$ can make coverage more difficult for a fixed data budget \cite{fasshauer2011positive}. For a fixed training set and a normalized Gaussian kernel, \eqref{eq:power-function} gives $\mathcal P(z)\to1$ as $\mb k(z)\to0$, corresponding to online regressors far from the retained offline windows in the kernel-induced geometry. This coverage contribution is separate from the finite-window reconstruction relation and disturbance residual associated with Assumption~\ref{ass:residual}.
The power function is directly computable from the offline regressors and current regressor.

\begin{Remark}
\textcolor{black}{The exact RKHS-membership condition in
	Assumption~\ref{ass:krr} can be relaxed over the compact regressor
	region $\m Z_L^+$. If $\Phi_L^i=g_L^i+r_L^i$, $g_L^i\in\m H$, $\|g_L^i\|_{\m H}\leq\tau_g$, and $|r_L^i(z)|\leq\varepsilon_{\rm app}$ on this region, the same interpolation argument gives}
$
\mathcal E_{i,{\rm app}}(z):=\tau_g\mathcal P(z)
+(\bar\delta_{\rm off}+\varepsilon_{\rm app})
\|K^{-1}\mb k(z)\|_1
+\lambda\left|\tilde x^iK^{-1}K_\lambda^{-1}\mb k(z)\right|
+\varepsilon_{\rm app},
$
\textcolor{black}{where $\mathcal E_{\rm app}(z):=\sqrt{\sum_i\mathcal E_{i,{\rm app}}^2(z)}$ replaces $\mathcal E(z)$ in \eqref{eq:batch-residual-bound}. The two approximation terms account for the offline training regressors
	and the current online regressor, respectively.}
\end{Remark}

\color{black}
\color{black}
\subsection{Online Formulation of KNMHE}\label{sec:tangent-qp}
\textcolor{black}{We next incorporate the learned KRR map \eqref{eq:krr-predictor} into an online estimator. The estimation horizon is set equal to the predictor window $L$.
}\textcolor{black}{Let $\hat{\mb x}_k\in\R^{n(L+1)}$ denote the decision variable obtained by stacking the estimated state sequence over the horizon, and let $\Pi_j$ select its $j$th state block.} For $Q,R\succ0$ and $\rho\in(0,1]$, define the discounted block weights
\begin{equation}\label{eq:block-weights}
\begin{aligned}
\color{black}Q_L&\color{black}:=\diag(\rho^LQ,\rho^{L-1}Q,\ldots,Q),\\
\color{black}R_L&\color{black}:=\diag(\rho^{L-1}R,\rho^{L-2}R,\ldots,R).
\end{aligned}
\end{equation}
\textcolor{black}{Let $\nu_k\in\R^{pL}$ be a penalized measurement-noise correction applied to the output entries of the measured regressor through $z_k-E_L\nu_k$, and let $\mb r_k\in\R^{n(L+1)}$ denote the state-stack residual.}

For an arrival weight $P\succ0$, consider first the nonconvex KNMHE reference formulation in which the
output-window correction enters the learned KRR map directly:
\color{black}\begin{subequations}\label{eq:nonconvex-reference}
\begin{align}
\hspace{-0.7em}
\min_{\hat{\mb x}_k,\nu_k,\mb r_k}~
&\rho^L\|\Pi_0\hat{\mb x}_k-x_{k-L}^{\rm a}\|_P^2
+\|\mb r_k\|_{Q_L}^2+\|\nu_k\|_{R_L}^2\\
\text{s.t.}\quad
&\hat{\mb x}_k=\hat\Phi_L(z_k-E_L\nu_k)+\mb r_k,\\
&\Pi_j\hat{\mb x}_k\in\m X,\quad j\in\I_{[0,L]},
\end{align}
\end{subequations}\color{black}
where $x_{k-L}^{\rm a}$ denotes \textcolor{black}{a fixed prior state estimate for the first state block}.
\textcolor{black}{\textcolor{black}{Although the KRR map is fitted offline, its nonlinear dependence on the optimization variable $\nu_k$ generally makes \eqref{eq:nonconvex-reference} nonconvex, }which motivates the predictor linearization developed next.}
Using \eqref{eq:krr-jacobian}, define the predictor Jacobian with respect to the output window as
\begin{equation}\label{eq:tangent-objects}
B_k:=\nabla\hat\Phi_L(z_k)E_L\in\R^{n(L+1)\times pL}.
\end{equation}
For any correction $\nu_k$ satisfying
$\{z_k-sE_L\nu_k:s\in[0,1]\}\subseteq\m Z_L^+$, Taylor's formula gives
\begin{flalign}
	\hat\Phi_L(z_k-E_L\nu_k)
	&=\hat\Phi_L(z_k)-B_k\nu_k+\varepsilon_k^{\rm t}(\nu_k),\label{eq:taylor}\\
	\varepsilon_k^{\rm t}(\nu_k)
	&=\int_0^1\!\big[\nabla\hat\Phi_L(z_k)-\nabla\hat\Phi_L(z_k-sE_L\nu_k)\big]\nonumber
	\\
	&\qquad\times E_L\nu_k\,\mathrm{d}s.\nonumber
\end{flalign}
Under Assumption~\ref{ass:krr}, let $\ell_J$ be a Lipschitz
constant of $\nabla\hat\Phi_L$ on $\m Z_L^+$. Applying this bound to the remainder in \eqref{eq:taylor} yields
\begin{flalign*}
\|\varepsilon_k^{\rm t}(\nu_k)\|
&\leq\int_0^1s\ell_J\|E_L\nu_k\|^2\,\mathrm ds
=\frac{\ell_J}{2}\|E_L\nu_k\|^2.
\end{flalign*}
\textcolor{black}{At each time $k$, the predictor is linearized once about the zero-correction point $z_k$, so $\hat\Phi_L(z_k)$ and $B_k$ are fixed before optimization.}
\textcolor{black}{For a linear kernel, $\hat\Phi_L$ is affine with a constant Jacobian, so the Taylor remainder in \eqref{eq:taylor} vanishes and the following affine formulation is exact.}

\textcolor{black}{Using this first-order linearization gives the following affine auxiliary-variable formulation:}
\begin{subequations}\label{eq:expanded-qp}
\begin{align}
\hspace{-0.7em}\color{black}\min_{\hat{\mb x}_k,\nu_k,\mb r_k}\quad
&\color{black}\rho^L\|\Pi_0\hat{\mb x}_k-x_{k-L}^{\rm a}\|_P^2
+\|\mb r_k\|_{Q_L}^2+\|\nu_k\|_{R_L}^2\label{eq:expanded-cost}\\
\color{black}\text{s.t.}\quad
&\color{black}\hat{\mb x}_k=\hat\Phi_L(z_k)\color{black}-B_k\nu_k\color{black}+\mb r_k,\\
&
\color{black}\Pi_j\hat{\mb x}_k\in\m X,\ j\in\I_{[0,L]}.
\end{align}
\end{subequations}

Since $\hat\Phi_L(z_k)$ and $B_k$ are fixed and $\m X$ is polyhedral, \eqref{eq:expanded-qp} is a QP. The subsequent optimality-based error analysis requires only a nonempty closed convex state set. The remainder in \eqref{eq:taylor} quantifies the predictor approximation omitted from \eqref{eq:expanded-qp}. Let $\hat{\mb x}_k^*$ be the state-stack component of an optimizer of \eqref{eq:expanded-qp}. \textcolor{black}{\textcolor{black}{The current state estimate is $\hat x_k:=\Pi_L\hat{\mb x}_k^*$.} An initial estimate $\hat x_0\in\m X$ is supplied from prior information. \textcolor{black}{For $1\leq k<L$, the growing-horizon startup phase uses $x_0^{\rm a}:=\hat x_0$. For $k\geq L$, the stored estimate is used as the arrival prior, i.e., $x_{k-L}^{\rm a}=\hat x_{k-L}$.}}

\begin{Proposition}[State-only formulation]
	\label{prop:equivalence}
	The affine auxiliary-variable formulation~\eqref{eq:expanded-qp}
	is equivalent, in terms of the optimal state trajectory, to the
	following state-only QP:
	\begin{subequations}\label{eq:reduced-qp}
		\begin{align}
			\min_{\hat{\mb x}_k}\quad
			&\color{black}\rho^L
			\|\Pi_0\hat{\mb x}_k-x_{k-L}^{\rm a}\|_P^2
			\color{black}+\|\hat{\mb x}_k-\hat\Phi_L(z_k)\|_{W_k}^2
			\label{eq:reduced-cost}\\
			\color{black}\text{s.t.}\quad
			&\color{black}\Pi_j\hat{\mb x}_k\in\m X,\quad
			j\in\I_{[0,L]},
		\end{align}
	\end{subequations}
	where the weighting matrix is
	\begin{equation}\label{eq:metric}
		W_k:=
		\left(
		Q_L^{-1}+B_kR_L^{-1}B_k^\top
		\right)^{-1}.
	\end{equation}
	Problem~\eqref{eq:reduced-qp} is a strictly convex QP with a unique
	optimizer.
\end{Proposition}
\begin{pf}
For fixed $\hat{\mb x}_k$, let $\zeta_k=\hat{\mb x}_k-\hat\Phi_L(z_k)$ and
$\Lambda_k=B_k^\top Q_LB_k+R_L\succ0$. The equality in \eqref{eq:expanded-qp} gives $\mb r_k=\zeta_k+B_k\nu_k$. Hence, the part of the objective that depends on $(\nu_k,\mb r_k)$ can be written as
\begin{flalign*}
J_k^\nu(\zeta_k,\nu_k)
&:=\|\zeta_k+B_k\nu_k\|_{Q_L}^2+\|\nu_k\|_{R_L}^2\\
&=\zeta_k^\top Q_L\zeta_k+2\nu_k^\top B_k^\top Q_L\zeta_k
+\nu_k^\top \Lambda_k\nu_k.
\end{flalign*}
The first-order condition for minimizing
$J_k^\nu(\zeta_k,\nu_k)$ over $\nu_k$ is
$\nabla_{\nu_k}J_k^\nu
=2\Lambda_k\nu_k+2B_k^\top Q_L\zeta_k=0$.
Since $\Lambda_k\succ0$, the conditional minimizer is unique. It is
$\nu_k^*(\hat{\mb x}_k)
=-\Lambda_k^{-1}B_k^\top Q_L\zeta_k$.
Substituting this minimizer into $J_k^\nu$ and using
$\Lambda_k\nu_k^*(\hat{\mb x}_k)
=-B_k^\top Q_L\zeta_k$ gives
\begin{flalign*}
	J_k^\nu\bigl(\zeta_k,\nu_k^*(\hat{\mb x}_k)\bigr)
	&=\zeta_k^\top Q_L\zeta_k
	-\nu_k^*(\hat{\mb x}_k)^\top\Lambda_k
	\nu_k^*(\hat{\mb x}_k)\\
	&=\zeta_k^\top
	\left(
	Q_L-Q_LB_k\Lambda_k^{-1}B_k^\top Q_L
	\right)\zeta_k\\
	&=\|\zeta_k\|_{W_k}^2.
\end{flalign*}
The last equality follows from the matrix inversion lemma and
\eqref{eq:metric}. For fixed $\hat{\mb x}_k$, the residual is
$\mb r_k=\zeta_k+B_k\nu_k^*(\hat{\mb x}_k)$.
The arrival cost and state constraints are unaffected by this
minimization. Therefore, the two formulations have the same optimal state trajectory.

Since $Q_L,R_L\succ0$, \eqref{eq:metric} gives $W_k\succ0$. Hence, \eqref{eq:reduced-cost} is coercive and strictly convex, so \eqref{eq:reduced-qp} admits a unique minimizer. \qed
\end{pf}

\textcolor{black}{By Assumption~\ref{ass:krr} and compactness of $\m Z_L^+$,
there exists a finite constant $\bar b$ such that $\|B_k\|\leq\bar b$
for all $z_k\in\m Z_L^+$.} Since matrix inversion reverses the semidefinite order,
\eqref{eq:metric} gives the bounds
\begin{flalign}
	\omega I&\preceq W_k\preceq Q_L,\label{eq:metric-bounds}\\
	\omega:&=
\bigl[
\lambda_{\max}(Q_L^{-1})
+\bar b^2\lambda_{\max}(R_L^{-1})
\bigr]^{-1}.\nonumber
\end{flalign}
Through \(B_k\), the weighting matrix \(W_k\) retains the first-order effect of output corrections on the predicted state sequence. Since \(W_k\preceq Q_L\), output corrections reduce the penalty on state-stack mismatch along directions captured by \(B_k\).
 As $R_L$ increases, $W_k$ approaches $Q_L$, while $B_k=0$ gives $W_k=Q_L$. When the state constraints are inactive, \textcolor{black}{the optimizer coincides with the unconstrained minimizer, and} the first-order condition of \eqref{eq:reduced-qp} gives
\begin{equation}\label{eq:terminal-correction}
\hat x_k=\Pi_L\hat\Phi_L(z_k)+\rho^L\Pi_L\Gamma_k^{-1}\Pi_0^\top P
\bigl(x_{k-L}^{\rm a}-\Pi_0\hat\Phi_L(z_k)\bigr),
\end{equation}
where $\Gamma_k:=W_k+\rho^L\Pi_0^\top P\Pi_0$.
\textcolor{black}{Hence, off-diagonal time blocks of $W_k$ can transmit the mismatch between the prior estimate and the predictor's initial-state block to the current state estimate. If $B_k=0$, then $W_k=Q_L$ and $\Gamma_k$ is block diagonal, so the second term in \eqref{eq:terminal-correction} vanishes. With active state constraints, the current-state block remains independent of the prior estimate in this block-diagonal case, although it may be projected onto $\m X$.}

\textcolor{black}{Algorithm~\ref{alg:tangent} outlines the key implementation steps of the proposed KNMHE, using horizon $k$ during startup and horizon $L$ thereafter, with the regressor, predictor, weights, and state stack defined accordingly.}

\begin{algorithm}[t]
	\caption{Implementation of KNMHE}\label{alg:tangent}
	\begin{algorithmic}[1]
		\State \textcolor{black}{\textbf{Offline:} using synchronized input-output-state data, select $L$, $\kappa$, and $\lambda$, and fix $P$, $Q$, $R$, and $\rho$.}
		\State \textcolor{black}{For each $\ell\in\I_{[1,L]}$, form length-$\ell$ windows, fit $\hat\Phi_\ell$, and obtain its Jacobian analytically.}
		\State \textcolor{black}{\textbf{Startup:} initialize and store $\hat x_0$. For $1\leq k<L$, solve the horizon-$k$ QP with $x_0^{\rm a}=\hat x_0$ and store $\hat x_k$.}
		\State \textcolor{black}{\textbf{Online ($k\geq L$):} Construct $z_k$, retrieve the stored $\hat x_{k-L}$, and set
			$x_{k-L}^{\rm a}=\hat x_{k-L}$.}
		\State \textcolor{black}{Evaluate $\hat\Phi_L(z_k)$ and $B_k$, and compute $W_k$ by
		\eqref{eq:metric}.}
		\State \textcolor{black}{Solve \eqref{eq:reduced-qp}; return and store $\hat x_k=\Pi_L\hat{\mb x}_k^*$.}
	\end{algorithmic}
\end{algorithm}

\subsection{\textcolor{black}{Estimation Error Analysis}}\label{sec:analysis}
We derive an estimation-error bound for KNMHE from feasibility
and optimality of \eqref{eq:reduced-qp}, using the prediction-error
bound in \eqref{eq:batch-residual-bound}.
Define $\eta_k:=\|\Pi_L\Gamma_k^{-1/2}\|$ and the following coefficients:
\begin{equation}\label{eq:query-coefficients}
	\begin{aligned}
		\chi_k:=\rho^L\eta_k
		\|\Gamma_k^{-1/2}\Pi_0^\top P\|,\quad
		c_k:=\eta_k\|\Gamma_k^{-1/2}W_k\|.
	\end{aligned}
\end{equation}

\begin{Theorem}[\textcolor{black}{Estimation-error bound}]\label{the:actual-qp}
Under Assumptions~\ref{ass:residual}--\ref{ass:krr}, suppose $K\succ0$. \textcolor{black}{Then, for every $k\geq L$ with $z_k\in\m Z_L^+$, the current state estimate $\hat x_k$ returned by \eqref{eq:reduced-qp} satisfies}
\begin{flalign}
\|x_k-\hat x_k\|
&\leq\eta_k\Big(
\|\hat\Phi_L(z_k)-\mb x_k\|_{W_k\Gamma_k^{-1}W_k}\nonumber\\
&\qquad+\rho^L\|x_{k-L}-\hat x_{k-L}\|_
{P\Pi_0\Gamma_k^{-1}\Pi_0^\top P}\Big)\label{eq:directional-qp-bound}\\
&\leq\chi_k\|x_{k-L}-\hat x_{k-L}\|
+c_k\mathcal R_k.\label{eq:actual-qp-bound}
\end{flalign}
\end{Theorem}
\begin{pf}
\textcolor{black}{Since the actual state trajectory lies in $\m X$, the true state sequence $\mb x_k$ is a feasible point of \eqref{eq:reduced-qp}.} Using $x_{k-L}^{\rm a}=\hat x_{k-L}$, expanding the objective in \eqref{eq:reduced-cost} gives
$\hat{\mb x}^\top\Gamma_k\hat{\mb x}-2b_k^\top\hat{\mb x}$ up to terms independent of $\hat{\mb x}$, where
$b_k=W_k\hat\Phi_L(z_k)+\rho^L\Pi_0^\top P\hat x_{k-L}$. Set $e_k:=\hat{\mb x}_k^*-\mb x_k$ and $a_k:=\hat x_{k-L}-x_{k-L}$. Since $\Pi_0\mb x_k=x_{k-L}$, the variational inequality for the unique minimizer $\hat{\mb x}_k^*$ of \eqref{eq:reduced-qp}, evaluated at the feasible point $\mb x_k$, expands as
\begin{equation*}
\begin{aligned}
0&\leq\langle\Gamma_k\hat{\mb x}_k^*-b_k,\mb x_k-\hat{\mb x}_k^*\rangle\\
&=-\|e_k\|_{\Gamma_k}^2
+\langle e_k,W_k(\hat\Phi_L(z_k)-\mb x_k)\rangle+\rho^L\langle e_k,\Pi_0^\top Pa_k\rangle.
\end{aligned}
\end{equation*}
The result is immediate if $e_k=0$. Otherwise, rearranging the displayed inequality and applying Cauchy--Schwarz in the dual $\Gamma_k$ norms give
\begin{flalign*}
&\|e_k\|_{\Gamma_k}^2
\leq\langle e_k,W_k(\hat\Phi_L(z_k)-\mb x_k)\rangle
+\rho^L\langle e_k,\Pi_0^\top Pa_k\rangle\\
&\leq\|e_k\|_{\Gamma_k}
(\|W_k(\hat\Phi_L(z_k)-\mb x_k)\|_{\Gamma_k^{-1}}+\rho^L
\|\Pi_0^\top Pa_k\|_{\Gamma_k^{-1}}).
\end{flalign*}
Canceling $\|e_k\|_{\Gamma_k}$ gives
\begin{flalign*}
\|e_k\|_{\Gamma_k}\leq{}&
\|\hat\Phi_L(z_k)-\mb x_k\|_{W_k\Gamma_k^{-1}W_k}+\rho^L\|a_k\|_{P\Pi_0\Gamma_k^{-1}\Pi_0^\top P},
\end{flalign*}
where the two quadratic forms are positive semidefinite because $\Gamma_k\succ0$. Since $\|\Pi_Le_k\|\leq\eta_k\|e_k\|_{\Gamma_k}$, this proves \eqref{eq:directional-qp-bound}. Applying the induced spectral-norm bounds in \eqref{eq:query-coefficients} and then \eqref{eq:batch-residual-bound} proves \eqref{eq:actual-qp-bound}. \qed
\end{pf}

\textcolor{black}{The present error recursion follows from QP optimality and the batch-state prediction-error bound, in contrast to model-based NMHE analyses based on incremental input/output-to-state stability (incremental-IOSS) \cite{schiller2023lyapunov,knufer2023nonlinear}. The Taylor remainder in \eqref{eq:taylor} quantifies the predictor-level affine approximation.}
\begin{Corollary}[\textcolor{black}{$L$-step estimation-error contraction}]\label{cor:contraction}
Suppose the conditions of Theorem~\ref{the:actual-qp} hold, and let
$\bar c_L:=\sqrt{\lambda_{\max}(Q_L)/\omega}$. Consider an input-output trajectory with $z_\ell\in\m Z_L^+$, $\ell\geq L$, for which, for some $\bar\chi_L\in[0,1)$, the coefficients in \eqref{eq:query-coefficients} satisfy
$
\chi_\ell\leq\bar\chi_L$, $\ell\geq L.
$
Then, for $k=r+jL$ with $r\in\I_{[0,L-1]}$ and $j\geq1$,
\begin{equation}\label{eq:unrolled-bound}
\|x_k-\hat x_k\|\leq
\bar\chi_L^j\|x_r-\hat x_r\|
+\bar c_L\sum_{s=0}^{j-1}\bar\chi_L^s\mathcal R_{k-sL}.
\end{equation}
If $\sup_{\ell\geq L}\mathcal R_\ell\leq\bar{\mathcal R}$, then
$
\limsup_{k\to\infty}\|x_k-\hat x_k\|\leq
\frac{\bar c_L\bar{\mathcal R}}{1-\bar\chi_L}.
$
\end{Corollary}
\begin{pf}
Fix $r\in\I_{[0,L-1]}$. {\color{black}First, the residual gain $c_k$ is uniformly bounded. From $\Gamma_k\succeq W_k\succeq\omega I$ and $W_k\preceq Q_L$ in \eqref{eq:metric-bounds}, we have $\eta_k\leq\omega^{-1/2}$ and $\|\Gamma_k^{-1/2}W_k\|\leq\sqrt{\lambda_{\max}(Q_L)}$, and hence $c_k\leq\sqrt{\lambda_{\max}(Q_L)/\omega}=\bar c_L$. Combining this bound with $\chi_\ell\leq\bar\chi_L$ in \eqref{eq:actual-qp-bound} and iterating along the subsequence $k=r+jL$ gives \eqref{eq:unrolled-bound}. If $\mathcal R_\ell\leq\bar{\mathcal R}$, the residual sum is bounded by $\bar{\mathcal R}(1-\bar\chi_L^j)/(1-\bar\chi_L)$. Since $\bar\chi_L<1$, the initial-error term vanishes as $j\to\infty$, and taking the limit in each of the $L$ residue classes yields the stated limit-superior bound.}\qed
\end{pf}
\textcolor{black}{In \eqref{eq:unrolled-bound}, the initial-error term decays exponentially over successive $L$-step intervals, and the asymptotic error bound is proportional to $\bar{\mathcal R}$.} The nominal reconstruction contribution is $\bar c_LL_{\Psi,x}\bar e_{\rm rec}^{0}/(1-\bar\chi_L)$, with $L_{{\rm rec},w}$ entering through $L_w=L_{\Psi,w}+L_{\Psi,x}L_{{\rm rec},w}$. Thus, $\bar\chi_L$ governs both decay and residual amplification.

{\color{black}
\textcolor{black}{A sufficient condition for uniform contraction on $\m Z_L^+$ is $\sup_{z\in\m Z_L^+}\chi(z)<1$.} For a fixed KRR predictor and fixed estimator weights, $\chi_k=\chi(z_k)$ is a deterministic function of the input-output regressor and is computable without solving the online QP. \textcolor{black}{The contraction coefficient can be assessed in two complementary ways.} First, $\chi(z)$ can be evaluated pointwise at regressors obtained from measured or simulated trajectories, or sampled from a prescribed region within $\m Z_L^+$. This provides a numerical assessment of the contraction-coefficient condition on the sampled set. Denser sampling improves coverage, while extending these pointwise checks to a uniform bound below one over the entire region requires verified bounds on the variation of $\chi(z)$ between samples.

\textcolor{black}{Second,} a uniform sensitivity bound on $\m Z_L^+$ yields an analytic sufficient condition. Using $\|\Pi_0\|=\|\Pi_L\|=1$, $\Gamma_k\succeq W_k$, and \eqref{eq:metric-bounds}, the coefficient in \eqref{eq:query-coefficients} satisfies
\begin{equation}\label{eq:coarse-coefficients}
\chi_k
\leq\rho^L\|\Gamma_k^{-1}\|\|P\|
\leq\frac{\rho^L\lambda_{\max}(P)}{\omega}.
\end{equation}
Using the uniform bound $\|B(z)\|\leq\bar b$ on $\m Z_L^+$, combining \eqref{eq:block-weights} and \eqref{eq:coarse-coefficients} \textcolor{black}{gives the following sufficient condition on the tuning parameters $(P,Q,R,\rho)$}
\[
\lambda_{\max}(P)
\left[\lambda_{\max}(Q^{-1})
+\rho\bar b^2\lambda_{\max}(R^{-1})\right]<1.
\]
When satisfied, this condition guarantees $\chi(z)<1$ uniformly on $\m Z_L^+$. It is generally more conservative than direct evaluation because the local dependence through $B(z)$, $W(z)$, and $\Gamma(z)$ is replaced by the scalar bound $\bar b$.

}

\color{black}
\section{\textcolor{black}{Application to a Reactor-Separator Process}}\label{sec:sim}\label{sec:rsp}
\subsection{\textcolor{black}{Process, Data, and Evaluation Setup}}
We consider a simulated nonlinear reactor-separator process to evaluate the full KNMHE approach. The process consists of two continuous stirred-tank reactors and a flash separator with recycle. \textcolor{black}{The continuous-time mass- and energy-balance model and parameter values are taken from \cite{liu2009distributed}.} The system has nine states: $x_{\mathbf{A}i}$ and $x_{\mathbf{B}i}$ denote the mass fractions of components $\mathbf A$ and $\mathbf B$, respectively, and $T_i$ denotes the temperature of vessel $i$, $i=1,2,3$. \textcolor{black}{The output variables are the three vessel temperatures $T_i$, while the manipulated inputs are the heat rates $q_i$, $i=1,2,3$.}
\textcolor{black}{\textcolor{black}{The nominal model is discretized with sampling period $T_s=0.05\,\mathrm h$ (3 min) to generate the data.} Only the model-based NMHE baseline evaluates this discretized model online.}

\color{black}
The first $N=499$ synchronized samples of the offline record give $\tilde N=N-L=491$ training windows at $L=8$. Twenty independent trajectories, disjoint from training and final testing, are used for validation, and 100 paired trajectories are reserved for final testing. A piecewise-constant additive disturbance is applied to the state derivatives. Each component is drawn independently from a zero-mean Gaussian distribution with standard deviation \textcolor{black}{$\sigma_q=0.005$} in the corresponding state units per hour, clipped to $[-0.015,0.015]$, and held constant over each sampling interval $T_s$. \textcolor{black}{The measured temperatures satisfy $y_i=T_i+v_i$, where $v_i$ is drawn independently from a zero-mean Gaussian distribution with standard deviation $0.05\,\mathrm K$ and clipped to $[-0.15,0.15]\,\mathrm K$.} These noise settings are used in training, validation, and final testing. Inputs are held for five samples during training and ten samples during validation and final testing. The paired final trajectories share initial states and exogenous signals.

\textcolor{black}{\textcolor{black}{All estimators use the common physical-coordinate prior }$\hat x_0=[0.29210,\allowbreak 0.67534,\allowbreak 456.84715,\allowbreak 0.31170,\allowbreak 0.65608,\allowbreak 450.48767,\allowbreak 0.12150,\allowbreak 0.68956,\allowbreak 440.50042]^\top$, \textcolor{black}{ordered by vessel as $(x_{\mathbf{A}i},x_{\mathbf{B}i},T_i)$.}} \textcolor{black}{Each trajectory is initialized at $\hat x_0+\xi$, with $\xi=0$ for training and independent components $\xi_j\sim\mathcal N(0,0.1^2)$ in the corresponding state units for validation and testing. The system is propagated for one preliminary sampling interval, and the resulting state is taken as the retained initial state $x_0$.}

Regressors and state stacks are standardized using means and standard deviations from the offline record, with the same transformation shared by all methods during validation and online estimation. For $L=8$, the scaled regressor and state-stack dimensions are 48 and 81. \textcolor{black}{The KNMHE weights and contraction coefficients are computed in standardized coordinates, with the coefficients applying to the corresponding state-error norm.} \textcolor{black}{For trajectory $s$ over the retained indices $\mathcal T$, the root-mean-square error (RMSE) in the original state coordinates is ${\rm RMSE}_s:=\sqrt{\frac{1}{n|\mathcal T|}\sum_{k\in\mathcal T}\|x_k^{(s)}-\hat x_k^{(s)}\|^2}$. Final RMSE is evaluated over indices 100--300 and is the primary performance metric over all nine states.} \textcolor{black}{\textcolor{black}{Because the nine states have different physical units, this aggregate RMSE is coordinate dependent;} normalized root-mean-square error (NRMSE) and the separate mass-fraction errors are reported where relevant for interpretation.} NRMSE uses the same definition after dividing each state-error component by its training standard deviation $s_{x,j}$: full-stack, \textcolor{black}{initial,} and terminal NRMSE retain, respectively, all state blocks, \textcolor{black}{the first block,} and the last block of each predicted window, while tail NRMSE applies the same definition to the online terminal estimates over the same indices.

\textcolor{black}{Across the common final-test trajectories, the table reports mean RMSE, sample standard deviation (SD), and 95\% Student-$t$ confidence intervals (CIs) for the mean.} Two-sided paired $t$-tests use Holm adjustment \cite{holm1979simple}.

\subsection{\textcolor{black}{Estimator Configuration and Validation}}
KNMHE solves the state-only QP in \eqref{eq:reduced-qp} \textcolor{black}{with nonnegativity constraints on the physical state components}. The reactor comparison includes KNMHE, the nonconvex KNMHE reference formulation in \eqref{eq:nonconvex-reference}, the direct KRR state estimate $\Pi_L\hat\Phi_L(z_k)$, the KNMHE variant obtained by setting $B_k=0$, model-based NMHE, and kernelized Koopman-MHE. The KRR-based variants use the same data, scaling, kernel, and $\lambda$.

\textcolor{black}{Data-adapted kernel learning provides alternatives to selecting parameters within a fixed kernel family \cite{owhadi2019kernel,hamzi2021learning,lengyel2025kernel}. \textcolor{black}{The KRR predictor uses a Gaussian kernel.}} For KNMHE, $\color{black}(L,\color{black}\rho\color{black},P,Q)=(8,\color{black}0.95\color{black},200I,600I)$ is fixed. The grid contains 12 values of $\gamma$ from $10^{-6}$ to $10^{-1/2}$ and 25 logarithmically spaced ridge values from $10^{-12}$ to $1$, excluding candidates that yield numerically ill-conditioned $K_\lambda$. \textcolor{black}{For each $\gamma$, $\lambda$ is selected by closed-form multi-output leave-one-out cross-validation (LOOCV) \cite{cawley2010overfitting} using the standardized full-state-stack prediction error. The value $\gamma=10^{-4}$ is then chosen based on mean terminal NRMSE over the 20 validation trajectories. At this value, $\lambda=3.1623\times10^{-7}$ is selected by LOOCV. Finally, $R=15000I$ is selected from seven candidates based on validation performance, and all parameters are fixed before final testing.}

\begin{figure}[!t]
	\centering
	{\color{black}\includegraphics[width=7.8cm,keepaspectratio]{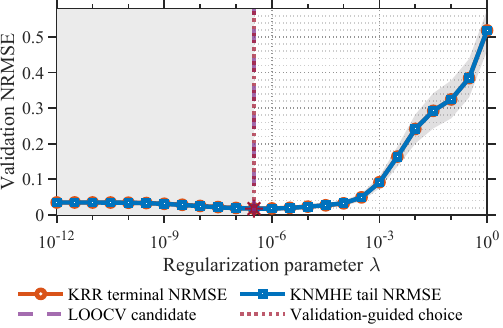}}
	\color{black}
	\caption{Validation normalized root-mean-square error (NRMSE) versus $\lambda$ at fixed $\gamma,L,P,Q,R,$ and $\rho$: trajectory means and 95\% intervals for the KRR terminal predictor and online KNMHE tail. The LOOCV-selected ridge parameter coincides with the minimum of the terminal-predictor validation curve. The gray region contains ridge values excluded by the numerical conditioning criterion.}
	\label{fig:lambda}
\end{figure}

For the fixed KRR predictor, full-stack, \textcolor{black}{initial-block,} and terminal NRMSEs (mean $\pm$ SD) on the 20 validation trajectories are $0.04971\pm0.01370$, \textcolor{black}{$0.11361\pm0.03311$}, and $0.01786\pm0.00267$, respectively. Figure~\ref{fig:lambda} shows the corresponding $\lambda$ sensitivity: KNMHE tail NRMSE is 0.017428 at the selected value and has a minimum of 0.017425 at $\lambda=10^{-6}$; with the predictor fixed, varying $R$ from $1500I$ to $15000I$ changes tail NRMSE by only $2.63\times10^{-4}$.

\textcolor{black}{The kernelized Koopman-MHE baseline combines a kernel Koopman representation \cite{kevrekidis2016kernel} with constrained MHE in lifted coordinates \cite{yin2023data}. Using the same offline record and scaling, affine lifted dynamics and an output map are fitted to 498 training transitions, with the nine physical states augmented by eight Gaussian-Gram spectral features. \textcolor{black}{The kernel parameter $10^{-3}$ and ridge parameter $10^{-4}$ are selected based on validation performance.} At $L=8$, base weights are constructed from inverse lifted-coordinate variances and inverse mean squared regression residuals and normalized so that the output-cost weights have unit median diagonal. \textcolor{black}{The arrival, dynamics, and output multipliers $10^{-1.5}$, $10$, and 1, respectively, are selected based on validation performance with $\rho=0.95$.} Physical-state nonnegativity is imposed, and eliminating the lifted auxiliary variables yields a state-only QP.}

\textcolor{black}{The model-based NMHE is independently tuned at $L=8$. Its diagonal base weights use the nominal discrete disturbance and measurement-noise scales, $T_s\sigma_q=2.5\times10^{-4}$ and $0.05\,\mathrm K$, respectively: $(Q_{\rm b})_{jj}\propto(T_s\sigma_q/s_{x,j})^{-2}$ and $(R_{\rm b})_{jj}\propto(0.05/s_{y,j})^{-2}$, where $s_{x,j}$ and $s_{y,j}$ are the training standard deviations. A common scaling sets the median diagonal entry of $R_{\rm b}$ to one. \textcolor{black}{At $\rho=0.95$, $P_{\rm mb}=10^{0.5}I$, $Q_{\rm mb}=Q_{\rm b}$, and $R_{\rm mb}=R_{\rm b}$ are selected based on validation performance; with these weights fixed, validation then gives $\rho_{\rm mb}=1$.}}

\color{black}
Reported times cover each estimator update, including predictor and Jacobian evaluation, problem assembly, and numerical solution as required by each method. Data scaling, window extraction, and offline computations are excluded. Computations used an Intel i7-14700K CPU. \color{black}QPs were solved with OSQP, \color{black}while nonlinear programs were solved with IPOPT using CasADi for derivative evaluation \cite{andersson2019casadi,stellato2020osqp}.

\subsection{\textcolor{black}{Estimation Results}}

\begin{table}[!t]
\color{black}
\centering
\caption{Performance comparison for the reactor-separator process over 100 paired trajectories.}
\label{tab:reactor-results}
\footnotesize
\setlength{\tabcolsep}{2.5pt}
\begin{tabular}{@{}
		>{\raggedright\arraybackslash}m{2.3cm}
		>{\centering\arraybackslash}m{2.5cm}
		>{\centering\arraybackslash}m{1.3cm}
		>{\centering\arraybackslash}m{1.7cm}@{}}
	\toprule
	Method &
{\centering
RMSE\par
mean $\pm$ SD\par
95\% CI} &
Time (ms/step) &
Adjusted $p$ vs. KNMHE\\
	\midrule
	KNMHE &
	$0.01544\pm0.00217$\newline
	$[0.01501,0.01587]$ &
	4.00 & --\\[2pt]
	Nonconvex\newline KNMHE &
	$0.01544\pm0.00217$\newline
	$[0.01501,0.01587]$ &
	28.40 & $0.0598$\\[2pt]
	KRR predictor &
	$0.01614\pm0.00230$\newline
	$[0.01568,0.01659]$ &
	0.28 & $3.37\times10^{-6}$\\[2pt]
	KNMHE ($B_k=0$) &
	$0.01614\pm0.00230$\newline
	$[0.01568,0.01659]$ &
	0.41 & $3.37\times10^{-6}$\\[2pt]
	Kernelized\newline Koopman-MHE &
	$0.01998\pm0.00204$\newline
	$[0.01957,0.02039]$ &
	0.46 & $6.26\times10^{-37}$\\[2pt]
	Model-based\newline NMHE &
	$0.01010\pm0.00090$\newline
	$[0.00992,0.01028]$ &
	19.59 & $1.10\times10^{-45}$\\
	\bottomrule
\end{tabular}
\end{table}

\begin{figure}[!t]
\centering
{\color{black}\includegraphics[width=8cm,keepaspectratio]{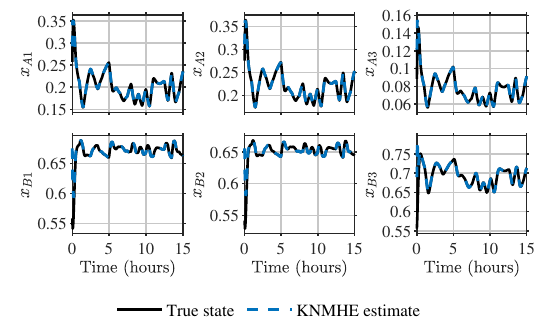}}
\color{black}
\caption{State estimates along a fixed test trajectory for the reactor-separator process. Only the two unmeasured mass fractions in each vessel are shown.}
\label{fig:state-estimates}
\end{figure}

\begin{figure}[!t]
	\centering
	{\color{black}\includegraphics[width=8cm,keepaspectratio]{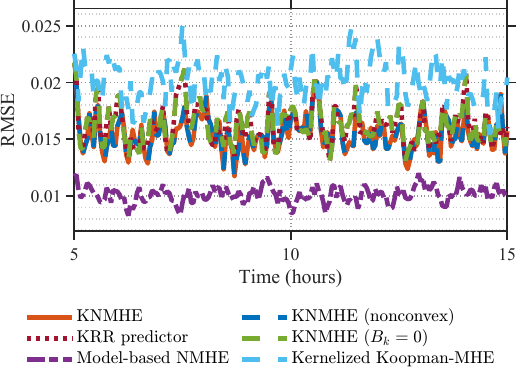}}
	\begingroup
	\color{black}
	\caption{RMSE over 100 paired trajectories at each time instant for the reactor-separator process.}
	\label{fig:rmse}
	\endgroup
\end{figure}

\textcolor{black}{As reported in Table~\ref{tab:reactor-results}, model-based NMHE achieves the lowest RMSE, while KNMHE uses about 20.4\% of its online computation time.} KNMHE reduces mean RMSE by 22.72\% relative to kernelized Koopman-MHE, at higher online cost due to its regressor-dependent Jacobian and weighting-matrix construction. Compared with the nonconvex reference, KNMHE has a paired mean RMSE difference of $6.43\times10^{-8}$ (KNMHE minus reference) and uses 14.10\% of its online computation time. Figure~\ref{fig:state-estimates} shows the KNMHE estimates of the six unmeasured mass fractions along a fixed test trajectory. Across the 100 paired test trajectories, mean RMSE for these six states decreases from $2.5899\times10^{-4}$ for direct KRR to $2.5324\times10^{-4}$ for KNMHE, a 2.22\% reduction. The aggregate mean RMSE reduction is 4.32\%, as shown in Figure~\ref{fig:rmse}. The terminal estimates of KNMHE ($B_k=0$) and direct KRR agree to numerical precision on these trajectories. \textcolor{black}{This is consistent with the block-diagonal case following \eqref{eq:terminal-correction}, where setting $B_k=0$ removes the arrival contribution to the current-state estimate.}

At the recovered optimal correction $\nu_k^*$, the root-mean-square Taylor remainder $\|\varepsilon_k^{\rm t}(\nu_k^*)\|/\sqrt{n(L+1)}$ has 95th percentile $3.51\times10^{-6}$ on the validation regressors. The maximum $\chi_k$ is 0.3970 on validation and 0.4020 over 20100 final-test regressors. \textcolor{black}{These values provide a trajectory-wise check of the contraction coefficient on the sampled validation and test regressors in $\m Z_L^+$.}

In the fixed-parameter sweep over $L=1,\ldots,12$, the KRR predictor is refitted at each horizon while $\gamma$, $\lambda$, $P$, $Q$, $R$, and $\rho$ are fixed at their $L=8$ values. The sweep gives sampled $\chi_k<1$ at every horizon, yet terminal NRMSE at $L=1$ is 0.27197. Full-stack NRMSE is smallest at $L=7$ (0.04893), versus 0.04971 at the retained $L=8$, with maximum sampled coefficients 0.4235 and 0.3970, respectively. \textcolor{black}{This illustrates that $\chi_k<1$ governs contraction of the prior-estimation-error term but does not by itself ensure small estimation error.}

With all other predictor settings fixed, using 64, 384, and 491 retained training windows gives terminal NRMSEs of 0.03899, 0.01843, and 0.01786, respectively, on the same validation trajectories. Refitting KRR after adding independent zero-mean Gaussian perturbations with standard deviation 0.05 to the standardized offline state-stack labels gives terminal NRMSE $0.04490\pm0.00137$ (mean $\pm$ SD) across ten perturbations.

\textcolor{black}{As a parameter-mismatch study, 100 paired trajectories are generated with independent, trajectory-wise constant relative perturbations drawn from $\mathcal U[-5\%,5\%]$ in the reaction-rate prefactors $k_1$ and $k_2$ and the recycle flow rate $F_r$ of the simulated plant. The KNMHE predictor, the nominal model used by model-based NMHE, and both estimators' settings are retained from the nominal case. KNMHE gives RMSE $0.52061\pm0.33333$, versus $0.45760\pm0.30292$ for nominal-model NMHE. The paired KNMHE-minus-NMHE mean difference is $0.06301$, with 95\% CI $[0.05144,0.07459]$. Compared with the nominal case, both estimators exhibit substantially larger errors, indicating sensitivity to these parameter variations when their nominal models or predictors and tuning settings are retained.}

Additional batch predictors use the same 491 training windows and 20 validation trajectories. Configurations are selected by mean terminal validation NRMSE over five training runs, with validation early stopping for the neural network, and are fixed. With one fitted predictor per method fixed before final testing, random Fourier feature (RFF) ridge regression, random forest, and a shallow neural network give final RMSE values (mean $\pm$ sample SD) of $0.01670\pm0.00237$, $0.87631\pm0.29714$, and $0.06828\pm0.01300$, respectively, versus $0.01614\pm0.00230$ for KRR over the 100 common test trajectories.

\section{Conclusion}\label{sec:conclusion}
\textcolor{black}{In this paper, we developed a strictly convex, state-only QP formulation of KNMHE \textcolor{black}{using a KRR batch predictor trained on offline input-output and state data}. A first-order expansion and elimination of the output correction led to a weighting matrix determined by the predictor Jacobian. Under the stated reconstruction and KRR assumptions, we derived an estimation-error recursion from the prediction-error bound and QP optimality conditions. We further established an asymptotic estimation-error bound when the contraction coefficient remains uniformly below one and the prediction residuals are bounded. The reactor-separator case study demonstrated that the proposed method achieved estimation accuracy close to that of the locally solved nonconvex formulation at a lower online computational cost, with contraction coefficients below one at all evaluated validation and test regressors.}

\section*{\textcolor{black}{Declaration of Generative AI and AI-assisted technologies in the writing process}}
\textcolor{black}{During the revision of this work, the authors used ChatGPT to improve readability and clarity of the manuscript and to support consistency checks of the mathematical exposition. The authors have reviewed and edited all AI-assisted content as needed and take full responsibility for the content of the publication. All mathematical arguments were verified by the authors.}

\color{black}
\setlength{\bibsep}{0pt}
\renewcommand{\bibfont}{\footnotesize}
\bibliographystyle{References}
\begingroup
\newcommand{\KNMHEmarknewreference}[1]{\expandafter\def\csname KNMHEnewreference@#1\endcsname{}}
\KNMHEmarknewreference{flaus1997moving}
\KNMHEmarknewreference{wolff2025gp}
\KNMHEmarknewreference{beintema2021encoder}
\KNMHEmarknewreference{bouvrie2017quantities}
\KNMHEmarknewreference{rahimi2007random}
\KNMHEmarknewreference{holm1979simple}
\KNMHEmarknewreference{owhadi2019kernel}
\KNMHEmarknewreference{hamzi2021learning}
\KNMHEmarknewreference{lengyel2025kernel}
\KNMHEmarknewreference{cawley2010overfitting}
\KNMHEmarknewreference{andersson2019casadi}
\let\KNMHEoriginalbibitem\bibitem
\renewcommand{\bibitem}[2][]{%
  \par
  \ifcsname KNMHEnewreference@#2\endcsname\color{black}\else\color{black}\fi
  \if\relax\detokenize{#1}\relax
    \KNMHEoriginalbibitem{#2}%
  \else
    \KNMHEoriginalbibitem[#1]{#2}%
  \fi
}
\bibliography{References}
\endgroup

\begin{wrapfigure}{l}{0.23\columnwidth}
  \vspace{-1pt}
  \centering
  \includegraphics[width=0.9\columnwidth,height=1.15in,clip,keepaspectratio]{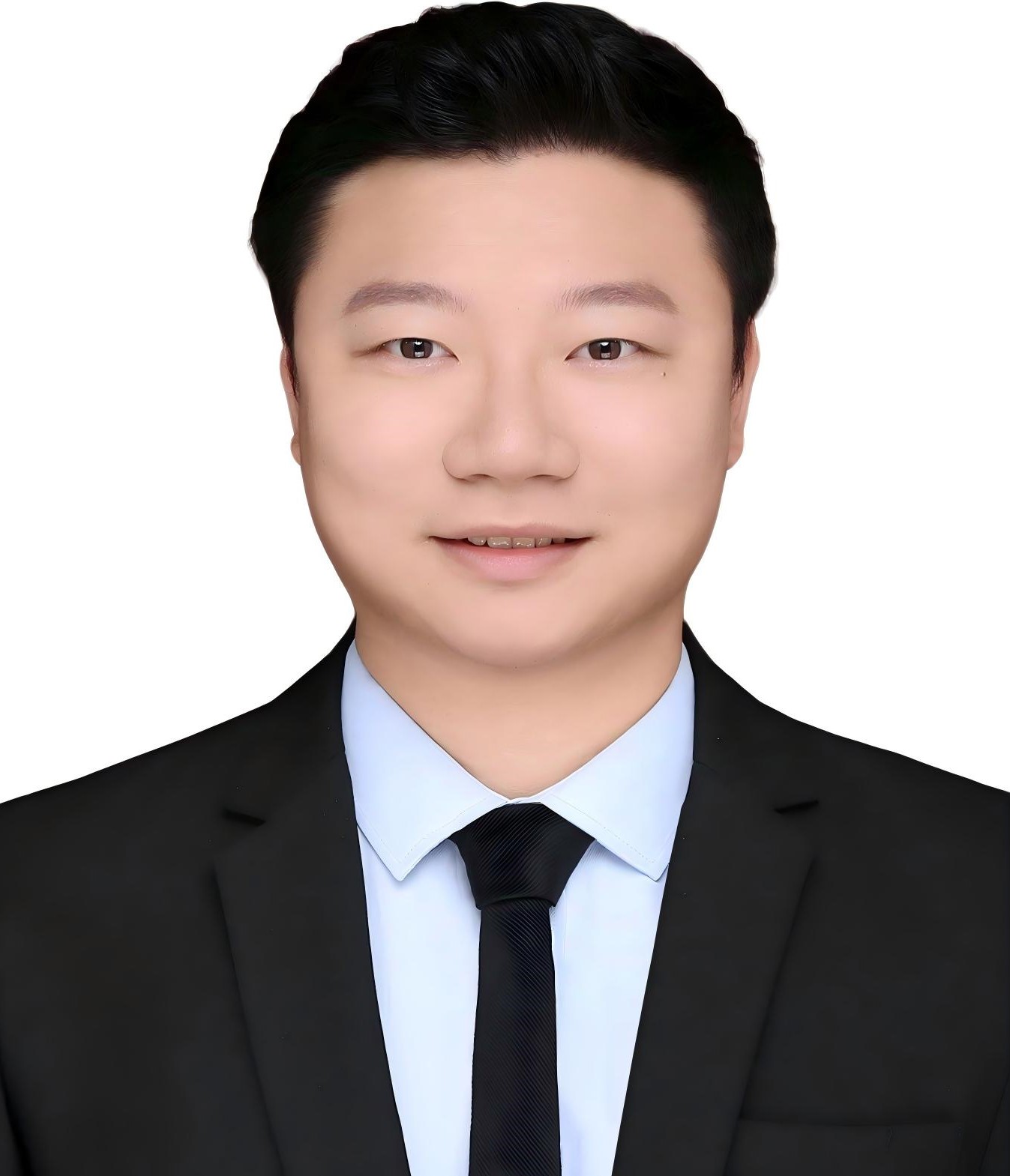}
  \vspace{-17pt}
\end{wrapfigure}
\noindent\textbf{Zenghong Huang} received the B.S. degree in automation and the Ph.D. degree in control science and engineering from the School of Automation, Guangdong University of Technology, Guangzhou, China, in 2019 and 2024, respectively. He is currently a Postdoctoral Research Fellow with the Nanyang Environment and Water Research Institute, Nanyang Technological University, Singapore. His research interests include data-driven estimation and control and distributed state estimation.

\vspace{8pt}

\begin{wrapfigure}{l}{0.23\columnwidth}
  \vspace{-9pt}
  \centering
\includegraphics[width=0.9\columnwidth,height=1.22in,clip,keepaspectratio]{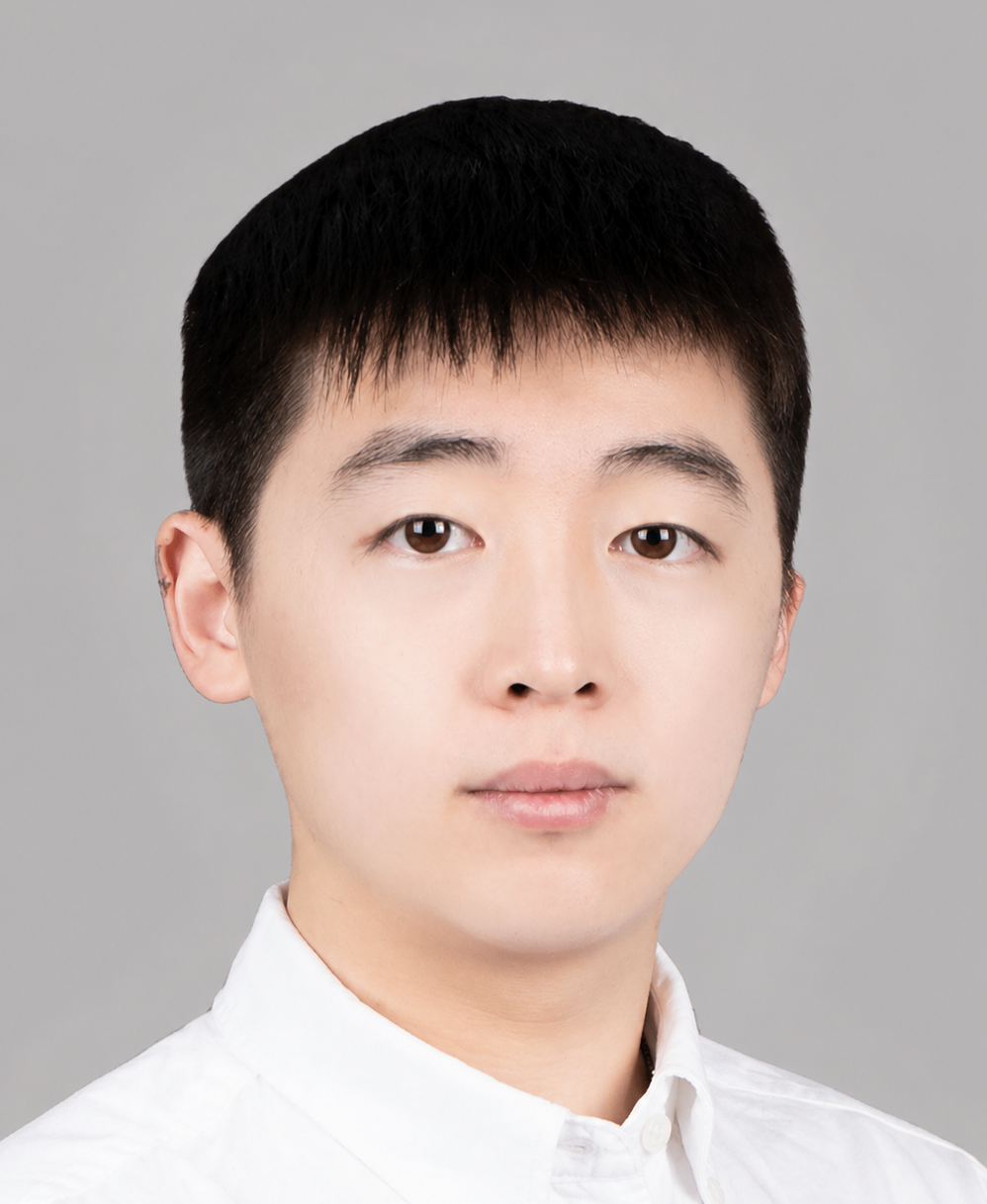}
  \vspace{-17pt}
\end{wrapfigure}
\noindent\textbf{Xuewen Zhang} received the B.S. degree from Northeastern University, China, in 2021, and the M.S. degree from National University of Singapore, Singapore, in 2022. He is currently pursuing the Ph.D. degree at Nanyang Technological University, Singapore. From August to December 2025, he was a visiting student at the Department of Chemical and Materials Engineering, University of Alberta, Canada. His research interests include learning-based modeling and control.

\vspace{8pt}

\begin{wrapfigure}{l}{0.23\columnwidth}
  \vspace{-9pt}
  \centering
\includegraphics[width=0.9\columnwidth,height=1.22in,clip,keepaspectratio]{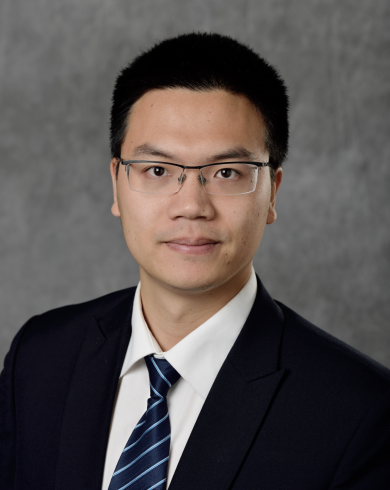}
  \vspace{-17pt}
\end{wrapfigure}
\noindent\textbf{Zhaojian Li} received the B.Eng. degree from Nanjing University of Aeronautics and Astronautics in 2010 and the M.S. and Ph.D. degrees in aerospace engineering (flight dynamics and control) from the University of Michigan, Ann Arbor, in 2013 and 2015, respectively. He is currently a Red Cedar Distinguished Associate Professor with the Department of Mechanical Engineering, Michigan State University. His research interests include learning-based control, nonlinear and complex systems, and robotics and automated vehicles. He was a recipient of the NSF CAREER Award.

\vspace{8pt}

\begin{wrapfigure}{l}{0.23\columnwidth}
  \vspace{-9pt}
  \centering
\includegraphics[width=0.9\columnwidth,height=1.22in,clip,keepaspectratio]{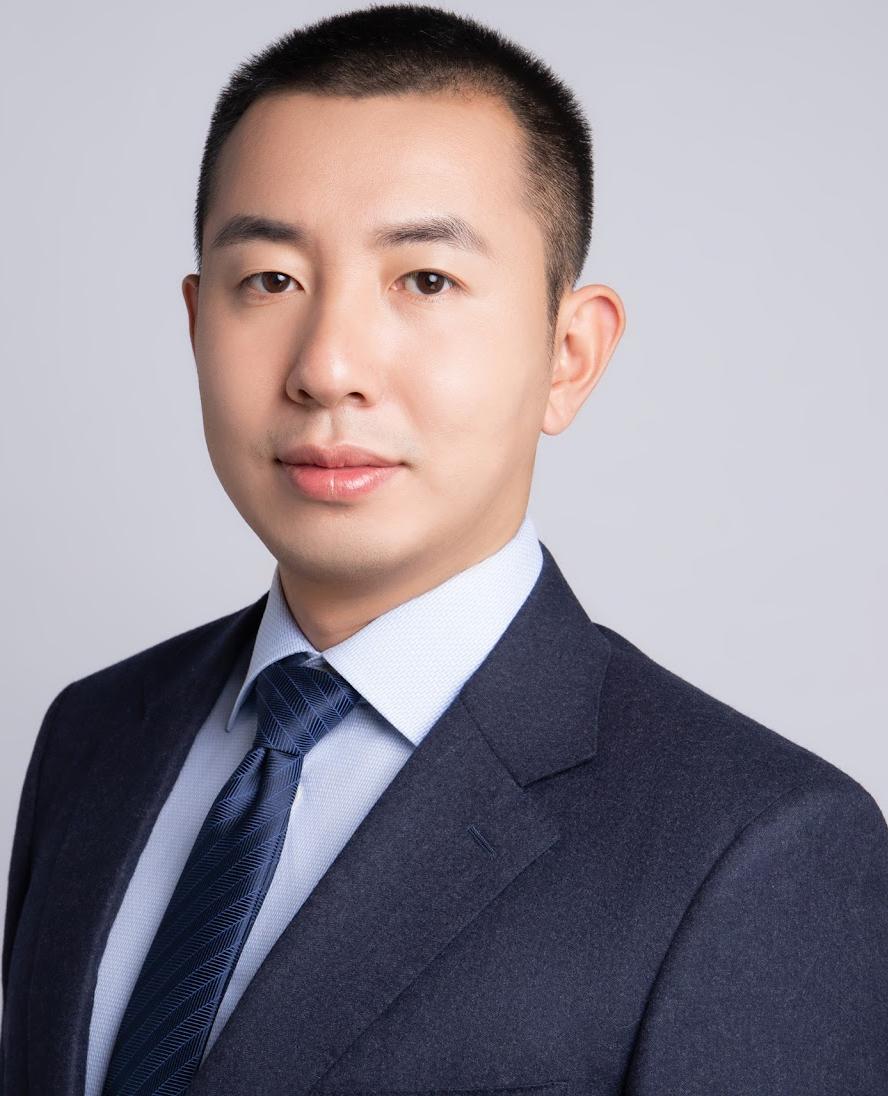}
  \vspace{-17pt}
\end{wrapfigure}
\noindent\textbf{Xunyuan Yin} received the Ph.D. degree in process control from the University of Alberta, Edmonton, AB, Canada, in August 2018. Between August 2018 and November 2021, he worked as a Postdoctoral Fellow at the University of Alberta. Currently, he is an Assistant Professor in the School of Chemistry, Chemical Engineering and Biotechnology at Nanyang Technological University, Singapore. His research interests include machine learning-based modeling and model predictive control, distributed state estimation, and applications to large-scale industrial systems. Currently, he is an Associate Editor for Control Engineering Practice, and Digital Chemical Engineering. He is a member of the IEEE Control Systems Society Conference Editorial Board.

\end{document}